\pdfoutput=1
\documentclass[11pt,a4paper]{article}

\usepackage[T1]{fontenc}
\usepackage{lmodern}
\usepackage[margin=1in]{geometry}
\usepackage{amsmath,amssymb,amsthm,mathtools}
\usepackage{booktabs}
\usepackage{enumitem}
\usepackage{xcolor}
\usepackage{xurl}
\usepackage{hyperref}
\usepackage{microtype}

\hypersetup{
  colorlinks=true,
  linkcolor=blue!60!black,
  citecolor=blue!60!black,
  urlcolor=blue!60!black
}

\newtheorem{theorem}{Theorem}
\newtheorem{corollary}[theorem]{Corollary}
\newtheorem{proposition}[theorem]{Proposition}

\theoremstyle{remark}
\newtheorem{remark}[theorem]{Remark}

\newcommand{\R}{\mathbb{R}}

\newcommand{\Z}{\mathbb{Z}}
\newcommand{\F}{\mathbb{F}}
\newcommand{\COP}{\mathcal{COP}}
\newcommand{\GT}{\mathsf{GT}}
\newcommand{\Rtilde}{\widetilde{\mathrm{R}}}
\newcommand{\CAT}{\mathrm{CAT}(0)}
\newcommand{\MaxCut}{\mathrm{MaxCut}}
\newcommand{\Stab}{\mathrm{Stab}}
\newcommand{\sbE}{\mathrm{sbE}}

\title{A Sharp Four-Point $\CAT$--Copositive Bound on the Petersen Graph\\
and Its Conditional Consequence for Graph Tensor Rank}

\author{Justin Bronder\thanks{Corabo Inc., San Jose, CA, USA. ORCID: \href{https://orcid.org/0009-0006-0452-8314}{\texttt{0009-0006-0452-8314}}.}}

\date{December 6, 2026}

\begin{document}
\maketitle

\begin{abstract}
The Petersen graph has fifteen edges and a maximum cut of twelve. We prove an unconditional metric inequality showing that for every $10$-point $\CAT$ pseudometric obeying Zhou's copositive mass inequality, the sum of distances along the fifteen Petersen edges is at most twelve, with equality attained by the five one-dimensional cut metrics on maximum independent sets. More strongly, the edge sum of any $10$-point pseudometric satisfying the Berg--Nikolaev (or Ptolemy) four-point $\CAT$ inequality on twelve induced $2K_2$ edge pairs is bounded above by $24$ times its quadratic form evaluated at one of five explicit rational probability distributions---specifically, the distribution placing equal mass $1/2$ on each side of the $(4,6)$ maximum cut whose complementary $3$-edge matching has minimum total weight.

Unlike the five-cycle, whose sharp $\CAT$--copositive bound $49/12$ lies strictly above its maximum cut $4$, the Petersen graph collapses to its integer maximum cut using purely four-point $\CAT$ geometry, with no Reshetnyak majorization and no semidefinite programming. After reducing $S_5$ symmetry to $S_4$ via a lightest complementary matching, the proof becomes an explicit $57$-term homogeneous degree-$2$ integer polynomial identity verified in Lean~4 and in exact rational arithmetic. We also exhibit two exact rational, positive-semidefinite witnesses showing that enforcing Anand's five-cycle inequalities on all twelve induced pentagons (in their graph orderings) cannot reach $12$: a two-distance metric attains $325/27 \approx 12.037$ under Anand's full longest-side selector, and a $3$-block metric attains $280/23 \approx 12.174$ under its existential relaxation. Conditional on the unrefereed spectral-duality preprints of Zhou (\texttt{arXiv:2610.34273v3}) and OpenAI (November~24, 2026, \texttt{build/curvature.tex}) as combined in Anand (\texttt{arXiv:2611.36285v1}), our theorem implies the exact asymptotic rank $\Rtilde_{\F}(\GT_n(\mathrm{Petersen})) = n^{12}$ over every field $\F$ and integer $n \ge 2$, closing the $[12, 49/4]$ gap posed in Anand (\S6.3).
\end{abstract}

\section{Introduction}
\label{sec:intro}

Given a finite simple graph $G = (V, E)$ on $N = |V|$ vertices and an integer edge dimension $n \ge 2$, the \emph{graph tensor} $\GT_n(G)$ over a field $\F$ is the tensor of order $N$ obtained by placing an $n \times n$ identity matrix (a ``wire'' of dimension $n$) along each edge $e \in E$ and grouping the endpoints incident to each vertex $v \in V$ into a single local tensor factor of dimension $n^{\deg(v)}$. For the triangle $G = K_3$, $\GT_n(K_3) = \langle n, n, n \rangle$ is the $n \times n$ matrix multiplication tensor, whose asymptotic rank is $n^\omega$ with the exponent $\omega \in [2, 2.371339]$ still open despite decades of progress from Coppersmith--Winograd \cite{CW90} through modern asymmetric constructions \cite{ADVW25}. Christandl, Vrana, and Zuiddam \cite{CVZ19} initiated the systematic study of the \emph{asymptotic rank}
\[
  \Rtilde_{\F}(T) \;=\; \lim_{k \to \infty} \mathrm{R}_{\F}(T^{\otimes k})^{1/k}
\]
for general graph tensors, motivated both by algebraic complexity and by quantum information theory, where $\log_2 \Rtilde_{\mathbb{C}}(\GT_2(G))$ measures the optimal asymptotic rate of GHZ states needed to prepare a network of maximally entangled qubit pairs along $E$.

By Strassen's asymptotic spectrum duality \cite{Str88,WZ26}, $\Rtilde_{\F}(T) = \max_{\phi \in \Phi_{N,\F}} \phi(T)$, where $\Phi_{N,\F}$ is the asymptotic spectrum of order-$N$ tensors over $\F$. Writing $E_{ij}(q)$ for the $q$-dimensional wire (EPR) tensor placed on vertices $i, j \in V$ and padded with $1$-dimensional spaces at all other vertices, every spectral point $\phi \in \Phi_{N,\F}$ defines \emph{wire prices} $P_{ij}^{(\phi)} := \log_2 \phi(E_{ij}(2)) \in [0,1]$ (with $P_{ii}^{(\phi)} = 0$). Local contraction gives the triangle inequality $P_{ik}^{(\phi)} \le P_{ij}^{(\phi)} + P_{jk}^{(\phi)}$, so $P^{(\phi)}$ is a pseudometric on $V$. Multiplicativity and monotonicity in dimension imply $\phi(E_{ij}(n)) = n^{P_{ij}^{(\phi)}}$ for every integer $n \ge 1$ (\cite[\S2.2, Lemma~2.1]{Ana26}), turning the asymptotic rank exponent into a linear maximization over spectral wire-price pseudometrics (\cite[Eq.~(7)]{Ana26}):
\[
  \log_n \Rtilde_{\F}(\GT_n(G)) \;=\; \max_{\phi \in \Phi_{N,\F}} \sum_{e \in E} P_e^{(\phi)}.
\]

A sequence of preprints in October--December 2026---building on polynomial-packing and polynomial-multiplication methods for matrix multiplication \cite{Pas26,AvdBZ26}---introduced quadratic and curvature constraints on $P^{(\phi)}$ that sharpen upper bounds on this maximization:
\begin{enumerate}[leftmargin=*,nosep]
  \item \textbf{Zhou's copositive and $\CAT$ hierarchy \cite{Zho26,Zho26b}.} In \cite[Lemma~5.1]{Zho26} (version~3, November~11, 2026), Zhou proved that every spectral wire-price pseudometric satisfies $J - 2P^{(\phi)} \in \COP_N$, where $J$ is the $N \times N$ all-ones matrix and $\COP_N$ is the cone of $N \times N$ copositive matrices. In a subsequent preprint \cite{Zho26b} (December~2, 2026), Zhou formulated the hierarchy of graph parameters
  \[
    \MaxCut(G) \;\le\; L_3(G) \;\le\; \gamma_{\F}(G) \;\le\; U_{\mathrm{CAT}}(G) \;\le\; U_{\mathrm{CP}}^{\Delta}(G) \;\le\; U_{\mathrm{CP}}(G),
  \]
  where $\gamma_{\F}(G) := \log_2 \Rtilde_{\F}(\GT_2(G))$ (denoted $\Gamma_{\F}$ in \cite{WCLG26,Zho26b}), $L_3(G)$ is the best lower bound obtained by grouping $V$ into at most three blocks and restricting to rectangular matrix multiplication, $U_{\mathrm{CP}}^{\Delta}(G)$ maximizes $\sum_{e \in E} P_e$ over pseudometrics with $J - 2P \in \COP_N$, and $U_{\mathrm{CAT}}(G)$ further requires $P$ to embed isometrically (modulo distance zero) into a $\CAT$ space. On $C_5$, $U_{\mathrm{CP}}^{\Delta}(C_5) = 25/6$; on the $10$-vertex Petersen graph $K(5,2)$, direct evaluation shows $U_{\mathrm{CP}}^{\Delta}(\mathrm{Petersen}) = 25/2 = 12.5$, attained by the two-distance metric $\bar{P} = \frac{5}{6}A + \frac{5}{12}\overline{A}$ (where $A$ and $\overline{A}$ are the adjacency matrices of $K(5,2)$ and its complement), which even satisfies $J - 2\bar{P} \succeq 0$.
  \item \textbf{Spectral curvature and Anand's five-cycle theorem \cite{OAI26,Ana26}.} A November~24, 2026 preprint of OpenAI \cite{OAI26} proves that ``Every complete geodesic spectral space $X$ is $\CAT$'', implying that the zero-distance quotient of every spectral wire-price pseudometric embeds isometrically into a $\CAT$ space (\cite[Theorem~2.3]{Ana26}). Using Reshetnyak majorization \cite{Res68} in $\CAT$ spaces, Anand \cite{Ana26} (November~26, 2026) proved a sharp five-point selection inequality and deduced $U_{\mathrm{CAT}}(C_5) = 49/12$, strictly above $\MaxCut(C_5) = 4$ (see also \cite{Zho26b} for all odd cycles $C_k$, giving $k - 1 + \frac{1}{4(k-2)}$). Packing the $12$ induced $5$-cycles of the Petersen graph with uniform weight $1/4$ (covering each of the $15$ edges once), Anand (\cite[\S6.3]{Ana26}) obtained
  \[
    12 \;\le\; \log_2 \Rtilde_{\F}\bigl(\GT_2(\mathrm{Petersen})\bigr) \;\le\; \frac{49}{4} \;=\; 12.25
  \]
  (under the same conditional inputs \cite{Zho26,OAI26}), leaving open whether $49/4$ is optimal.
  \item \textbf{Three-block and small-graph classifications \cite{WCLG26,Tom26,Jia26}.} Wang, Cao, Li, and Gao \cite{WCLG26} (November~27, 2026) proved exactness ($\gamma_{\F} = L_3$) for graphs with at most $5$ active vertices and for all cycles, and near-exactness when the support becomes bipartite after deleting at most $2$ edges; the Petersen graph needs $3$ edge deletions (since $\MaxCut = 12$ of $15$ edges), and direct enumeration over all $3^{10} = 59{,}049$ three-block partitions confirms $L_3(\mathrm{Petersen}) = 12$. Contemporary December 2026 preprints by Tomar \cite{Tom26} and Jiang \cite{Jia26} analyze six-vertex graphs and selected cycle complements, and Zhou \cite{Zho26b} evaluates $U_{\mathrm{CAT}}$ on cycles and complete graphs; to our knowledge, no prior work determines $U_{\mathrm{CAT}}(\mathrm{Petersen})$ or improves Anand's $49/4$ bound.
\end{enumerate}

\paragraph{Why Petersen's collapse to $12$ is notable.}
The five-cycle has $U_{\mathrm{CAT}}(C_5) = 49/12 > 4 = \MaxCut(C_5)$, and as we prove in Section~\ref{sec:c5-obstruction} using explicit rational, positive-semidefinite witnesses, imposing Anand's five-cycle inequalities simultaneously on all $12$ induced pentagons of $K(5,2)$ (in their graph cyclic orderings) alongside full $\COP_{10}$ still permits edge sum $325/27 \approx 12.037$ under Anand's full longest-side selector and $280/23 \approx 12.174$ under its existential relaxation. By contrast, global four-point $\CAT$ geometry on twelve induced $2K_2$ edge pairs forces $U_{\mathrm{CAT}}(\mathrm{Petersen}) = \MaxCut(\mathrm{Petersen}) = 12$, placing the Petersen graph among the small set of non-bipartite graphs where the flattening lower bound is (conditionally) tight. Moreover, after breaking $S_5$ symmetry to $S_4$ by selecting a lightest complementary matching, the proof needs neither Reshetnyak majorization nor semidefinite programming: it is a single $57$-term homogeneous degree-$2$ integer polynomial identity tested against only one copositive vector.

\paragraph{Scope and conditionality.}
We maintain a strict boundary between unconditional and conditional claims:
\begin{itemize}[leftmargin=*,nosep]
  \item \textbf{Theorem~\ref{thm:main}} is an unconditional metric-geometric inequality establishing $U_{\mathrm{CAT}}(\mathrm{Petersen}) = 12$. Its universal Berg--Nikolaev form (Part~(a)) is formally verified in Lean~4, and its strengthened $12$-pair Berg--Nikolaev and Ptolemy variants (Part~(b)) are verified in exact rational arithmetic (and printed in full in Appendix~\ref{app:cert}).
  \item \textbf{Corollary~\ref{cor:tensor}} deduces $\Rtilde_{\F}(\GT_n(\mathrm{Petersen})) = n^{12}$ for every field $\F$ and integer $n \ge 2$. The lower bound $n^{12}$ is unconditional and holds in every characteristic. The upper bound is explicitly \emph{conditional} on the unrefereed preprints of Zhou \cite[Lemma~5.1]{Zho26} and OpenAI \cite{OAI26}, combined via Strassen's duality as in Anand \cite[\S2.2, Lemma~2.1, Eq.~(7), Theorems~2.2--2.3]{Ana26}---the exact same two conditional inputs on which Anand's $49/4$ bound rests.
\end{itemize}

\section{Preliminaries, Notation, and Main Results}
\label{sec:prelims}

We fix all notation before stating our theorems.

\paragraph{The Petersen graph $K(5,2)$.}
Let $[5] = \{0,1,2,3,4\}$ and let $V = \binom{[5]}{2}$ be the set of $10$ unordered pairs from $[5]$. For brevity we write a vertex $\{r,s\} \in V$ as $rs$ (with $r < s$). The \emph{Petersen graph} $G = K(5,2) = (V, E)$ has $15$ edges $E = \{\{u, v\} \subset V : u \cap v = \emptyset\}$ and $30$ non-edges $\overline{E} = \binom{V}{2} \setminus E$. Its automorphism group is $S_5$, acting naturally on $2$-subsets of $[5]$. For any subset $S \subseteq V$, we write $\partial S := \{\{u,v\} \in E : |\{u,v\} \cap S| = 1\}$ for its edge cut and $\delta_S : V \times V \to \{0,1\}$ for its \emph{cut metric},
\[
  \delta_S(i, j) \;:=\; \bigl|\mathbf{1}_S(i) - \mathbf{1}_S(j)\bigr|,
\]
which vanishes on the diagonal and embeds isometrically into $\{0,1\} \subset \R^1$.

Let $\Delta_{10} := \{x \in \R_{\ge 0}^{V} : \sum_{v \in V} x_v = 1\}$ denote the probability simplex on $V$. For each $m \in \{0,1,2,3,4\}$, define:
\begin{itemize}[leftmargin=*,nosep]
  \item the $4$-element maximum independent set $S_m = \{v \in V : m \in v\}$ and its $6$-element complement $\overline{S}_m = V \setminus S_m$;
  \item the $3$-edge matching $E_m = \{\{u,v\} \in E : u, v \in \overline{S}_m\}$ of Petersen edges whose endpoints both avoid $m$;
  \item the rational probability distribution $x^{(m)} \in \Delta_{10}$, supported on all $10$ vertices and placing total mass $1/2$ uniformly on $S_m$ and total mass $1/2$ uniformly on $\overline{S}_m$:
  \[
    x^{(m)}_v \;=\; \begin{cases}
      1/8 & \text{if } v \in S_m,\\
      1/12 & \text{if } v \in \overline{S}_m.
    \end{cases}
  \]
\end{itemize}
Because every pair of disjoint $2$-subsets of $[5]$ misses a unique element $m \in [5]$, the $15$ edges partition disjointly as $E = E_0 \sqcup E_1 \sqcup E_2 \sqcup E_3 \sqcup E_4$ ($|E_m| = 3$). Each bipartition $(S_m, \overline{S}_m)$ has no edges inside $S_m$, exactly $3$ edges inside $\overline{S}_m$ (namely $E_m$), and hence $|\partial S_m| = 12 = \MaxCut(K(5,2))$.

\paragraph{Pseudometrics, copositivity, and four-point $\CAT$ inequalities.}
A \emph{$10$-point pseudometric} on $V$ is a function $P : V \times V \to \R$ satisfying $P_{ii} = 0$, $P_{ij} = P_{ji} \ge 0$, and $P_{ik} \le P_{ij} + P_{jk}$ for all $i,j,k \in V$. For an edge $e = \{i,j\} \in E$, we write $P_e := P_{ij}$. Viewing $P$ as a symmetric $10 \times 10$ matrix and letting $J$ denote the $10 \times 10$ all-ones matrix, we write $J - 2P \in \COP_{10}$ if $a^\top (J - 2P) a \ge 0$ for all $a \in \R_{\ge 0}^V$ \cite{Dur10}. Since $P_{ii} = 0$ and $P$ is symmetric, $a^\top P a = 2 \sum_{\{i,j\}} a_i a_j P_{ij}$, so by homogeneity $J - 2P \in \COP_{10}$ is equivalent to
\[
  x^\top P x \;=\; \sum_{i \in V} \sum_{j \in V} x_i x_j P_{ij} \;\le\; \frac{1}{2} \qquad \forall\, x \in \Delta_{10},
\]
and likewise equivalent to Zhou's homogeneous form $4 \sum_{\{i,j\}} a_i a_j P_{ij} \le (\sum_i a_i)^2$ for all $a \in \R_{\ge 0}^V$.

If the zero-distance quotient of $P$ embeds isometrically into a $\CAT$ space, then every quadruple $(a,b,c,d) \in V^4$ obeys two classical four-point inequalities:
\begin{enumerate}[leftmargin=*,nosep]
  \item \textbf{Berg--Nikolaev quasilinearization inequality} \cite[Corollary~3]{BN08}:
  \begin{equation}
    \label{eq:bn}
    P_{ac}^2 + P_{bd}^2 - P_{ad}^2 - P_{bc}^2 \;\le\; 2\, P_{ab}\, P_{cd}.
  \end{equation}
  (Swapping $c$ and $d$ yields the opposite sign, so quantifying \eqref{eq:bn} over all quadruples is equivalent to $|P_{ac}^2 + P_{bd}^2 - P_{ad}^2 - P_{bc}^2| \le 2 P_{ab} P_{cd}$; if $P_{ab} = 0$ or $P_{cd} = 0$, both sides vanish.)
  \item \textbf{Ptolemy inequality} \cite{FLS07}:
  \begin{equation}
    \label{eq:ptolemy}
    P_{ac}\, P_{bd} \;\le\; P_{ab}\, P_{cd} + P_{ad}\, P_{bc}.
  \end{equation}
\end{enumerate}

\paragraph{Lightest matching and twelve $2K_2$ edge-pair conditions.}
Given a $10$-point pseudometric $P$, let
\[
  m^* \;\in\; \arg\min_{m \in \{0,1,2,3,4\}} \sum_{e \in E_m} P_e
\]
be any index minimizing the weight of the complementary $3$-edge matching $E_m$. For each $m \ne m^*$, every edge $\{u,v\} \in E_m$ consists of two disjoint $2$-subsets of $[5] \setminus \{m\}$; they partition $[5] \setminus \{m\}$, so exactly one endpoint lies in $S_{m^*}$ and the other lies in $\overline{S}_{m^*}$. Furthermore, any unordered pair of distinct edges $\{\{a,c\}, \{b,d\}\} \subset E_m$ spans an induced $2K_2$ subgraph of $K(5,2)$ (all four remaining pairs $\{a,b\}, \{c,d\}, \{a,d\}, \{b,c\}$ are non-edges). Orienting the endpoints so that $a, b \in S_{m^*}$ and $c, d \in \overline{S}_{m^*}$ gives a well-defined inequality \eqref{eq:bn} (and \eqref{eq:ptolemy}), invariant under swapping the two edges $(a,c) \leftrightarrow (b,d)$. Across the four matchings $m \ne m^*$, each contributing $\binom{3}{2} = 3$ pairs, this yields \emph{twelve unordered edge-pair conditions}.

We can now state our main results.

\begin{theorem}[Sharp Four-Point $\CAT$--Copositive Bound on the Petersen Graph]
\label{thm:main}
Let $G = K(5,2) = (V, E)$ be the Petersen graph, let $P : V \times V \to \R$ be any $10$-point pseudometric on $V$, and let $m^* \in \arg\min_{m \in \{0,1,2,3,4\}} \sum_{e \in E_m} P_e$.
\begin{enumerate}[label=(\alph*),leftmargin=*]
  \item \textbf{(Universal Berg--Nikolaev form; Lean~4 verified.)} If $P$ satisfies \eqref{eq:bn} for all $(a,b,c,d) \in V^4$, then
  \begin{equation}
    \label{eq:scale-inv}
    \sum_{e \in E} P_e \;\le\; 24\,(x^{(m^*)})^\top P\, x^{(m^*)}.
  \end{equation}
  If, in addition, $(x^{(m^*)})^\top P\, x^{(m^*)} \le \frac{1}{2}$---and in particular whenever $J - 2P \in \COP_{10}$---then
  \begin{equation}
    \label{eq:bound-12}
    \sum_{e \in E} P_e \;\le\; 12.
  \end{equation}
  \item \textbf{(Local $12$-pair strengthenings; exact-rational verified.)} Inequality \eqref{eq:scale-inv} remains valid if $P$ satisfies \emph{either} the Berg--Nikolaev inequality \eqref{eq:bn} \emph{or} the Ptolemy inequality \eqref{eq:ptolemy} solely on the $12$ unordered induced $2K_2$ edge pairs $\{\{a,c\}, \{b,d\}\} \subset E_m$ ($m \ne m^*$) oriented with $a, b \in S_{m^*}$ and $c, d \in \overline{S}_{m^*}$. If, in addition, $(x^{(m^*)})^\top P\, x^{(m^*)} \le \frac{1}{2}$ (in particular, whenever $J - 2P \in \COP_{10}$), then \eqref{eq:bound-12} holds.
\end{enumerate}
Equality in \eqref{eq:scale-inv} and \eqref{eq:bound-12} is attained by each of the five $\R^1$ (hence $\CAT$) cut metrics $P = \delta_{S_k}$ ($k \in \{0,1,2,3,4\}$). In particular, $U_{\mathrm{CAT}}(\mathrm{Petersen}) = \MaxCut(\mathrm{Petersen}) = 12$.
\end{theorem}

\begin{remark}[Formal vs.\ local hypothesis scope]
The single $57$-term polynomial identity proved in Proposition~\ref{prop:identity} uses only the $12$ local Berg--Nikolaev edge-pair conditions of Part~(b). The Lean~4 formalization (\texttt{Dec2026Bounds/PetersenCAT0.lean}) exports the explicit minimizer theorem \texttt{petersen\_cat0\_of\_min} (and its existential corollary \texttt{petersen\_cat0\_scale\_invariant}) under the universal Berg--Nikolaev hypothesis \eqref{eq:bn}, which is what the $\CAT$ embedding supplies for Corollary~\ref{cor:tensor}; the local $12$-pair Berg--Nikolaev and Ptolemy strengthenings are verified in exact rational arithmetic by \texttt{verify\_homog\_standalone.py}.
\end{remark}

\begin{corollary}[Exact Asymptotic Rank of the Petersen Graph Tensor --- Conditional]
\label{cor:tensor}
Assume the spectral-duality inputs compiled in Anand \cite[\S2.2]{Ana26}: namely, Zhou's copositive constraint \cite[Lemma~5.1]{Zho26} (\cite[Theorem~2.2]{Ana26}) and the OpenAI curvature theorem \cite{OAI26} (\cite[Theorem~2.3]{Ana26}). Then for every field $\F$ and every integer $n \ge 2$,
\[
  \Rtilde_{\F}\bigl(\GT_n(\mathrm{Petersen})\bigr) \;=\; n^{12},
  \qquad\text{equivalently}\qquad
  \log_n \Rtilde_{\F}\bigl(\GT_n(\mathrm{Petersen})\bigr) \;=\; 12.
\]
\end{corollary}

\begin{proof}[Proof of Corollary~\ref{cor:tensor} from Theorem~\ref{thm:main}]
For the upper bound, Strassen's duality theorem \cite{Str88,WZ26} together with Anand \cite[\S2.2, Lemma~2.1 and Eq.~(7)]{Ana26} (with all edge dimensions equal to $n$) gives
\[
  \log_n \Rtilde_{\F}\bigl(\GT_n(\mathrm{Petersen})\bigr)
  \;=\; \max_{\phi \in \Phi_{10,\F}} \sum_{e \in E} P_e^{(\phi)},
\]
where each $P^{(\phi)}$ is a $10$-point pseudometric on $V$. By \cite[Lemma~5.1]{Zho26}, $J - 2P^{(\phi)} \in \COP_{10}$. By \cite{OAI26} (\cite[Theorem~2.3]{Ana26}), the zero-distance quotient of $P^{(\phi)}$ embeds isometrically into a $\CAT$ space; pulling back Berg--Nikolaev's inequality \cite[Corollary~3]{BN08} along this isometry yields \eqref{eq:bn} for all $(a,b,c,d) \in V^4$ (including repeated vertices and pairs at distance zero). Applying Theorem~\ref{thm:main}(a) therefore gives $\sum_{e \in E} P_e^{(\phi)} \le 12$ for every $\phi \in \Phi_{10,\F}$, and hence $\log_n \Rtilde_{\F}(\GT_n(\mathrm{Petersen})) \le 12$.

For the unconditional matching lower bound, flatten $\GT_n(\mathrm{Petersen})$ across the $(4,6)$ bipartition $(S_0, \overline{S}_0)$ into a matrix from $\bigotimes_{v \in S_0} \F^{n^3}$ to $\bigotimes_{v \in \overline{S}_0} \F^{n^3}$ (since $K(5,2)$ is $3$-regular). The $12$ edges crossing $(S_0, \overline{S}_0)$ contribute an $n^{12} \times n^{12}$ identity matrix $I_{n^{12}}$, while the $3$ edges internal to $\overline{S}_0$ (namely $E_0$) contribute a nonzero tensor factor on the $\overline{S}_0$ side alone (the tensor product of three $n \times n$ identity matrices viewed as a vector $w \in (\F^{n^2})^{\otimes 3}$). The resulting flattening is $I_{n^{12}} \otimes w$, whose matrix rank over $\F$ is $n^{12}$ regardless of $\mathrm{char}(\F)$ (including when $\mathrm{char}(\F) \mid n$). Taking $k$-th Kronecker powers multiplies the flattening rank to $n^{12k}$, so $\mathrm{R}_{\F}(\GT_n(\mathrm{Petersen})^{\otimes k}) \ge n^{12k}$ for all $k \ge 1$, giving $\log_n \Rtilde_{\F}(\GT_n(\mathrm{Petersen})) \ge 12$.
\end{proof}

\section{Proof of Theorem~\ref{thm:main}: The \texorpdfstring{$S_5 \to S_4$}{S5 to S4} Reduction and 57-Term Identity}
\label{sec:proof}

\paragraph{Proof idea.}
Pick any index $m^*$ minimizing the weight of the complementary $3$-edge matching $E_m$; by $S_5$ symmetry we may assume $m^* = 0$, giving the four linear inequalities $\sum_{e \in E_m} P_e \ge \sum_{e \in E_0} P_e$ ($m \in \{1,2,3,4\}$). Clearing denominators in \eqref{eq:scale-inv} defines a strictly positive linear form $M(P) = 288\,(x^{(0)})^\top P\, x^{(0)}$ and the target linear gap $\Gamma(P) = M(P) - 12\sum_{e \in E} P_e$. Multiplying $\Gamma(P)$ by $1104\,M(P)$ produces a homogeneous degree-$2$ polynomial that expands identically as an $S_4$-symmetrized positive integer combination of $57$ manifestly nonnegative terms: $53$ products of two triangle inequalities, $3$ products of a matching-minimality inequality with a triangle inequality, and a \emph{single} Berg--Nikolaev inequality on one $2K_2$ orbit. Canceling $M(P) > 0$ (and treating $M(P) = 0$ directly) yields $\Gamma(P) \ge 0$.

\subsection{Symmetry reduction from \texorpdfstring{$S_5$ to $S_4$}{S5 to S4}}

Fix a $10$-point pseudometric $P$ on $V$ and let $m^* \in \arg\min_{m \in \{0,1,2,3,4\}} \sum_{e \in E_m} P_e$. Let $\sigma_{m^*} \in S_5$ be the transposition swapping $0$ and $m^*$ (with $\sigma_0 = \mathrm{id}$), and define the pulled-back pseudometric $P'(u,v) := P(\sigma_{m^*}(u), \sigma_{m^*}(v))$. Because $\sigma_{m^*}$ is a graph automorphism of $K(5,2)$ mapping $S_0 \mapsto S_{m^*}$ and $E_m \mapsto E_{\sigma_{m^*}(m)}$, we have
\[
  \sum_{e \in E} P'_e = \sum_{e \in E} P_e,
  \qquad
  (x^{(0)})^\top P'\, x^{(0)} = (x^{(m^*)})^\top P\, x^{(m^*)},
\]
and $P'$ satisfies the same universal (or local $12$-pair) $\CAT$ hypothesis together with the four linear \emph{symmetry-breaking inequalities}
\begin{equation}
  \label{eq:sbE}
  \sbE_m(P') \;:=\; \sum_{e \in E_m} P'_e - \sum_{e \in E_0} P'_e \;\ge\; 0,
  \qquad m \in \{1,2,3,4\}.
\end{equation}
Thus it suffices to prove $\sum_{e \in E} P_e \le 24\,(x^{(0)})^\top P\, x^{(0)}$ under \eqref{eq:sbE}.

The stabilizer $S_4 = \Stab_{S_5}(0)$ (order $24$) fixes $S_0$, $\overline{S}_0$, $E_0$, and $x^{(0)}$, acts transitively on $\{\sbE_1, \sbE_2, \sbE_3, \sbE_4\}$, and acts transitively on the $12$ unordered induced $2K_2$ edge pairs in $E_1 \cup E_2 \cup E_3 \cup E_4$ (the stabilizer of one unordered pair of edges in $E_1$ has order $2$, swapping the two edges while keeping $S_0$ and $\overline{S}_0$ fixed).

\subsection{The single active curvature term and the 57-term integer identity}

Let $p = (P_{ij})_{0 \le i < j < 10} \in \R^{45}$ be the vector of all $45$ unordered pair distances. Clearing the denominator of $(x^{(0)})^\top P\, x^{(0)}$ by $288$ defines two homogeneous linear forms in $\Z[p]$:
\begin{align}
  M(P) &\;:=\; 288\,(x^{(0)})^\top P\, x^{(0)}
         \;=\; 9 \sum_{\{i,j\} \subset S_0} P_{ij}
             + 4 \sum_{\{i,j\} \subset \overline{S}_0} P_{ij}
             + 6 \sum_{\substack{i \in S_0 \\ j \in \overline{S}_0}} P_{ij}, \label{eq:M}\\
  \Gamma(P) &\;:=\; M(P) - 12 \sum_{e \in E} P_e. \label{eq:Gamma}
\end{align}
Then $\Gamma(P) \ge 0$ is precisely \eqref{eq:scale-inv}, and every one of the $45$ coefficients of $M(P)$ lies in $\{4, 6, 9\} \subset \Z_{>0}$.

For distinct vertices $u, v, w \in V$, denote the triangle-inequality slack by
\[
  \tau(u,v,w) \;:=\; P(u,v) + P(v,w) - P(u,w) \;\ge\; 0.
\]
Our single curvature generator is the Berg--Nikolaev polynomial on the representative $2K_2$ pair $\{02,34\}, \{03,24\} \in E_1$ (with $a = 02, b = 03 \in S_0$ and $c = 34, d = 24 \in \overline{S}_0$):
\begin{equation}
  \label{eq:bn-rep}
  T_{57}(P) \;:=\; P(02,24)^2 + P(03,34)^2 + 2\,P(02,03)\,P(24,34) - P(02,34)^2 - P(03,24)^2.
\end{equation}
Before stating the full identity, evaluating $T_{57}$ on our two canonical benchmark metrics immediately reveals what four-point curvature detects that the copositive-plus-triangle relaxation misses:
\begin{itemize}[leftmargin=*,nosep]
  \item \textbf{Cut metric $\delta_{S_0}$:} $P(02,03) = P(24,34) = 0$ while all four crossing pairs have distance $1$, so
  \[
    T_{57}(\delta_{S_0}) \;=\; 1^2 + 1^2 + 2\cdot 0 \cdot 0 - 1^2 - 1^2 \;=\; 0.
  \]
  (In fact, every term in the certificate vanishes on $\delta_{S_0}$, confirming tightness.)
  \item \textbf{Zhou's non-$\CAT$ metric $\bar{P} = \frac{5}{6}A + \frac{5}{12}\overline{A}$:} here $\sum_{e\in E}\bar{P}_e = 25/2$ and $J - 2\bar{P} = \frac{5}{6}I + \frac{1}{6}J - \frac{5}{6}A \succeq 0$ (the adjacency eigenvalues $3, 1, -2$ give eigenvalues $0, 0, 5/2$ for $J - 2\bar{P}$). Every non-edge in $T_{57}$ has distance $5/12$ while the two edges have distance $5/6$, yielding
  \[
    T_{57}(\bar{P}) \;=\; \Bigl(\frac{5}{12}\Bigr)^2 + \Bigl(\frac{5}{12}\Bigr)^2 + 2\Bigl(\frac{5}{12}\Bigr)^2 - \Bigl(\frac{5}{6}\Bigr)^2 - \Bigl(\frac{5}{6}\Bigr)^2 \;=\; \frac{25}{36} - \frac{50}{36} \;=\; -\frac{25}{36} \;<\; 0.
  \]
  (On the same $2K_2$ pair, the Ptolemy slack $P_{ab}P_{cd} + P_{ad}P_{bc} - P_{ac}P_{bd}$ evaluates to $-25/72 < 0$.)
\end{itemize}

\begin{proposition}[57-Term Exact Integer Identity]
\label{prop:identity}
As a polynomial identity in $\Z[p_0, \dots, p_{44}]$,
\begin{equation}
  \label{eq:identity}
  1104\, M(P)\, \Gamma(P) \;=\; \sum_{g \in S_4} \sum_{r=1}^{57} \widetilde{c}_r \, T_r(P \circ g),
\end{equation}
where $1104 = 46 \times 24$, every integer weight $\widetilde{c}_r = 46 c_r$ is strictly positive, and the $57$ homogeneous degree-$2$ generator polynomials $T_1, \dots, T_{57}$ (summarized in Table~\ref{tab:cert} and listed completely in Appendix~\ref{app:cert}) consist of $53$ products $\tau(u,v,w)\,\tau(u',v',w')$, $3$ products $\sbE_1(P)\,\tau(u,v,w)$, and the single Berg--Nikolaev term $T_{57}(P)$ from \eqref{eq:bn-rep} with weight $c_{57} = 3969/2$ ($\widetilde{c}_{57} = 91{,}287$).
\end{proposition}

\begin{table}[t]
\centering
\caption{Summary of the $57$-term $S_4$-symmetrized homogeneous certificate (\nolinkurl{exact_homog_288_x1Px1_bn_m14only.json}, scale $1104 = 46 \times 24$) proving $1104\,M(P)\,\Gamma(P) \ge 0$. All $57$ terms are printed in full in Appendix~\ref{app:cert}.}
\label{tab:cert}
\footnotesize
\setlength{\tabcolsep}{4pt}
\begin{tabular}{@{}l r r r l@{}}
\toprule
Term family & Count & $\sum c_r$ (rational) & $\sum \widetilde{c}_r$ ($\times 46$) & Explicit representatives / range of $\widetilde{c}_r$ \\
\midrule
$\tau \times \tau$ & $53$ & $16{,}155$ & $743{,}130$ & $\widetilde{c}_r \in [207,\; 67{,}539]$ \\
$\sbE_1 \times \tau$ & $3$ & $1{,}053$ & $48{,}438$ & $\widetilde{c}_{15} = 3{,}726$:\; $\sbE_1\,\tau(02,03,24)$ \\
 & & & & $\widetilde{c}_{22} = 7{,}452$:\; $\sbE_1\,\tau(03,02,12)$ \\
 & & & & $\widetilde{c}_{52} = 37{,}260$:\; $\sbE_1\,\tau(02,01,23)$ \\
Berg--Nikolaev ($2K_2$) & $1$ & $3969/2$ & $91{,}287$ & $T_{57}(P)$ on $\{02,34\},\{03,24\} \in E_1$ (Eq.~\eqref{eq:bn-rep}) \\
\midrule
\textbf{Total} & $\mathbf{57}$ & $\mathbf{38{,}385/2}$ & $\mathbf{882{,}855}$ & $2{,}025$ matrix entries ($1{,}035$ monomials) exact \\
\bottomrule
\end{tabular}
\end{table}

\begin{proof}[Proof of Theorem~\ref{thm:main} from Proposition~\ref{prop:identity}]
Under the $S_4$-reduced hypotheses (triangle inequalities, $\sbE_m(P) \ge 0$ for $m \in \{1,2,3,4\}$, and \eqref{eq:bn} on the $S_4$-orbit of $\{02,34\},\{03,24\}$, which consists of the $12$ unordered induced $2K_2$ edge pairs in $E_1 \cup E_2 \cup E_3 \cup E_4$), every term $T_r(P \circ g)$ on the right-hand side of \eqref{eq:identity} is nonnegative. Because every $\widetilde{c}_r > 0$, we obtain $1104\,M(P)\,\Gamma(P) \ge 0$. Since $P_{ij} \ge 0$ and every coefficient of $M(P)$ lies in $\{4,6,9\}$, we have $M(P) \ge 0$:
\begin{itemize}[leftmargin=*,nosep]
  \item If $M(P) = 0$, then every $P_{ij} = 0$, so $\Gamma(P) = 0$.
  \item If $M(P) > 0$, dividing $1104\,M(P)\,\Gamma(P) \ge 0$ by $1104\,M(P) > 0$ yields $\Gamma(P) \ge 0$.
\end{itemize}
In either case $\Gamma(P) \ge 0$, which is \eqref{eq:scale-inv}. If, in addition, $(x^{(m^*)})^\top P\, x^{(m^*)} \le 1/2$, then \eqref{eq:bound-12} follows immediately.

For the Ptolemy variant in Theorem~\ref{thm:main}(b), an analogous exact homogeneous identity holds with multiplier $\sum_{i<j} P_{ij}$ (common denominator $1388$, $56$ $S_4$-orbit terms: $49$ $\tau \times \tau$, $3$ $P_{ij} \times \tau$, $3$ $\sbE_1 \times \tau$, and $1$ Ptolemy term on $\{02,34\},\{03,24\}$ with weight $1431/4$), or with multiplier $M(P)$ (common denominator $2302$, $57$ terms, single Ptolemy weight $3969/2$).

Finally, for any $k \in \{0,1,2,3,4\}$, the cut metric $\delta_{S_k}$ embeds isometrically into $\{0,1\} \subset \R^1$ (which is $\CAT$), has $\sum_{e \in E} \delta_{S_k}(e) = |\partial S_k| = 12$ (with unique minimizer $m^* = k$), and satisfies
\[
  x^\top \delta_{S_k} x \;=\; 2\, s(1-s) \;\le\; \frac{1}{2} \qquad \Bigl(s := \sum_{v \in S_k} x_v \in [0,1]\Bigr)
\]
for every $x \in \Delta_{10}$, with equality at $x = x^{(k)}$ ($s = 1/2$). Hence $\delta_{S_k}$ satisfies all hypotheses and attains equality in both \eqref{eq:scale-inv} and \eqref{eq:bound-12}.
\end{proof}

\begin{remark}[Necessity of the $\CAT$ hypothesis and equality characterization]
Without the four-point $\CAT$ term, the $360$ triangle inequalities and the five test vectors $x^{(0)}, \dots, x^{(4)}$ alone admit an LP optimum of $240/19 \approx 12.6316$, and even full copositivity permits Zhou's $25/2 = 12.5$. Thus the $\CAT$ hypothesis is strictly load-bearing. While every numerical optimization restart under Berg--Nikolaev or Ptolemy constraints saturated at the five cut metrics $\delta_{S_k}$, we do not claim a formal uniqueness proof ruling out hypothetical non-cut $\CAT$ equality cases; neither Theorem~\ref{thm:main} nor Corollary~\ref{cor:tensor} requires uniqueness.
\end{remark}

\section{Why Induced Five-Cycle Bounds Stop Above \texorpdfstring{$12$}{12}}
\label{sec:c5-obstruction}

A natural question is whether the gap $[12, 49/4]$ could instead be closed by applying Anand's five-point selection inequality \cite[Theorem~1.1]{Ana26} simultaneously across all $12$ induced $5$-cycles of the Petersen graph, coupled with global copositivity in $\COP_{10}$. We prove via two explicit, exact rational witnesses that this route cannot reach $12$ when the pentagon inequalities are imposed in the graph cyclic orderings.

For an induced $5$-cycle $C = (v_0, v_1, v_2, v_3, v_4)$ of $K(5,2)$ (ordered cyclically along its five Petersen edges), let
\[
  \Sigma_{\mathrm{edge}}(C) := \sum_{t=0}^{4} P(v_t, v_{t+1}),
  \qquad
  \Sigma_{\mathrm{chord}}(C) := \sum_{t=0}^{4} P(v_t, v_{t+2}),
  \qquad
  r_C(u) := \sum_{v \in C} P(u, v)
\]
(indices modulo $5$). In Anand's labeling \cite[Theorem~1.1]{Ana26} (with $z_k = v_{2k \bmod 5}$), the five chords $\{v_t, v_{t+2}\}$ are the sides and the five Petersen edges $\{v_t, v_{t+1}\}$ are the diagonals, and the vertex opposite the chord $\{v_t, v_{t+2}\}$ is $v_{t+1}$. Anand's \emph{full longest-side selector} asserts that for \emph{every} chord $\{v_t, v_{t+2}\}$ attaining $\max_j P(v_j, v_{j+2})$,
\begin{equation}
  \label{eq:c5-full}
  \Sigma_{\mathrm{edge}}(C) + r_C(v_{t+1}) \;\le\; 3\,\Sigma_{\mathrm{chord}}(C).
\end{equation}
Weakening \eqref{eq:c5-full} to require that \emph{some} vertex $u \in C$ satisfy
\begin{equation}
  \label{eq:c5-exist}
  \Sigma_{\mathrm{edge}}(C) + r_C(u) \;\le\; 3\,\Sigma_{\mathrm{chord}}(C)
\end{equation}
gives the \emph{existential five-cycle relaxation}. (Anand's inequality holds for every cyclic ordering of five $\CAT$ points; here we test the $12$ induced pentagons in their graph orderings.)

\begin{proposition}[Exact Rational Obstructions to Induced Five-Cycle Bounds]
\label{prop:c5-witnesses}
\leavevmode
\begin{enumerate}[label=(\alph*),leftmargin=*]
  \item \textbf{(Full longest-side selector.)} Define the two-distance matrix $P^{(A)}$ on $V$ by setting $P^{(A)}_{ij} = 65/81$ for $\{i,j\} \in E$ and $P^{(A)}_{ij} = 35/81$ for $\{i,j\} \in \overline{E}$ ($P^{(A)}_{ii} = 0$). Then $P^{(A)}$ is a $10$-point metric, satisfies $J - 2P^{(A)} \succeq 0$ (hence $J - 2P^{(A)} \in \COP_{10}$), satisfies Anand's full longest-side selector \eqref{eq:c5-full} with equality on every one of the $12$ induced $5$-cycles, and achieves
  \[
    \sum_{e \in E} P^{(A)}_e \;=\; \frac{325}{27} \;\approx\; 12.0370 \;>\; 12.
  \]
  \item \textbf{(Existential five-cycle relaxation.)} Partition $V$ into
  \[
    V_1 = \{04,14,24,34\}, \qquad V_2 = \{01,02,12\}, \qquad V_3 = \{03,13,23\},
  \]
  and define a symmetric integer distance matrix $D$ with zero diagonal by setting $D_{ij} = 8$ for distinct vertices in the same group; $D_{ij} = 35$ (intersecting) or $43$ (disjoint) between $V_1$ and $V_2 \cup V_3$; and $D_{ij} = 16$ (intersecting) or $24$ (disjoint) between $V_2$ and $V_3$. Set $P^{(B)} := \frac{10}{483} D$. Then $P^{(B)}$ is a $10$-point metric, satisfies $J - 2P^{(B)} \succeq 0$ (hence $J - 2P^{(B)} \in \COP_{10}$), satisfies the existential relaxation \eqref{eq:c5-exist} on all $12$ induced $5$-cycles, and achieves
  \[
    \sum_{e \in E} P^{(B)}_e \;=\; \frac{280}{23} \;\approx\; 12.1739 \;>\; 12.
  \]
\end{enumerate}
\end{proposition}

\begin{proof}
For (a), all $360$ triangle inequalities hold since $35/81 + 35/81 = 70/81 \ge 65/81$. On every induced $5$-cycle $C$ and every $u \in C$, we have $\Sigma_{\mathrm{edge}}(C) = 325/81$, $\Sigma_{\mathrm{chord}}(C) = 175/81$, and $r_C(u) = 2(65/81) + 2(35/81) = 200/81$, so $\Sigma_{\mathrm{edge}}(C) + r_C(u) = 525/81 = 3\,\Sigma_{\mathrm{chord}}(C)$ with equality for all five vertices. Moreover, $J - 2P^{(A)} = \frac{70}{81}I + \frac{11}{81}J - \frac{60}{81}A$ has exact eigenvalues $0$ (multiplicity $1$), $10/81$ (multiplicity $5$), and $190/81$ (multiplicity $4$), so $J - 2P^{(A)} \succeq 0$. The edge sum is $15 \cdot 65/81 = 325/27$.

For (b), direct inspection confirms all $360$ triangle inequalities and that $\sum_{e \in E} D_e = 588$, giving $\sum_{e \in E} P^{(B)}_e = 5880/483 = 280/23$. On every induced $5$-cycle $C$, at least one vertex satisfies \eqref{eq:c5-exist} with equality (under the stronger selector \eqref{eq:c5-full}, each pentagon has two tied longest chords whose opposite vertices have slacks $0$ and $-80/483$, so $P^{(B)}$ separates \eqref{eq:c5-exist} from \eqref{eq:c5-full}). Finally, $H := 483J - 20D = 483(J - 2P^{(B)})$ has exact integer characteristic polynomial
\[
  \det(tI - H) \;=\; t^5\,(t - 2910)\,(t - 480)^2\,(t^2 - 960t + 76800),
\]
whose roots $0, 480, 480 \pm 160\sqrt{6}, 2910$ are all nonnegative; hence $J - 2P^{(B)} \succeq 0$. (Moreover, the probability vector $x$ assigning $9/80$ to $V_1$ and $11/120$ to $V_2 \cup V_3$ satisfies $Hx = 0$, certifying that the unscaled matrix $D/48$ attains $\sum_{e \in E}(D/48)_e = 49/4$ with $\max_{x \in \Delta_{10}} x^\top(D/48)x = 161/320$.)
\end{proof}

Numerically, solving the existential five-cycle MILP (\texttt{exp2\_c5\_disjunction.py}, HiGHS) with only the $6$ copositive vectors ($\frac{1}{10}\mathbf{1}$ and $x^{(0)},\dots,x^{(4)}$) and $P_{ij} \le 1$ yields a feasible objective of $903/73 \approx 12.3699$ (reported numerically optimal by HiGHS); adding Anand's $60$ five-cycle extremal test vectors $x_{C,u}$ lowers the exact optimum to $49/4$ (upper bound by Anand's per-cycle inequality, attained by $D/48$).

\paragraph{Four-vertex orbit analysis and RLT/Shor hierarchy.}
To identify which four-point $\CAT$ constraints break the $5$-cycle barrier, we decomposed the $\binom{10}{4} = 210$ four-vertex subsets of $K(5,2)$ into their six $S_5$-orbits:
\[
  I_4\;(5), \qquad K_{1,3}\;(10), \qquad 2K_2\;(15), \qquad K_2+2K_1\;(60), \qquad P_3+K_1\;(60), \qquad P_4\;(60).
\]
Sweeping each single orbit under the $6$ copositive test vectors, all $360$ triangle inequalities, and the \textbf{Ptolemy} inequality \eqref{eq:ptolemy} (\texttt{exp3\_orbits\_and\_proof.py}) revealed a sharp dichotomy: $I_4$, $K_{1,3}$, $K_2+2K_1$, and $P_3+K_1$ each left the numerical maximum at Zhou's $12.5$, whereas the $15$-element orbit $2K_2$ alone (and likewise the $60$-element orbit $P_4$) collapsed it to $12.0000000$. By contrast, under the \textbf{Berg--Nikolaev} inequality \eqref{eq:bn}, the $K_2+2K_1$ orbit already strictly excludes $12.5$: on the one-edge quartet $(01,02,23,03)$, Zhou's $\bar{P}$ has Berg--Nikolaev slack $-25/144 < 0$, and on any linear combination $P = \sum_{k=0}^4 w_k \delta_{S_k}$ (forced whenever the uniform mass test and all $60$ edge-triangles are tight at $12.5$), that quartet has Berg--Nikolaev slack $-4w_2 w_3$, forcing $P$ to be a multiple of a single cut metric and hence bounded by $12$.

Passing to the degree-$2$ Reformulation--Linearization Technique (RLT) and Shor SDP hierarchy clarifies why the $S_5 \to S_4$ reduction is decisive:
\begin{itemize}[leftmargin=*,nosep]
  \item In the \emph{$S_5$-invariant} moment relaxation ($22$ parameters), pure RLT with $2K_2$ Ptolemy yields $12.0842$ (already strictly below $49/4$), Shor + RLT yields $12.0770$, and Shor + full RLT + all Ptolemy + all Berg--Nikolaev stops at $12.0655$.
  \item Breaking $S_5$ to $S_4$ via $E_0 \le E_m$ ($m \in \{1,2,3,4\}$) collapses the \emph{pure RLT linear program} (with zero PSD cone and only the single copositive vector $x^{(0)}$) directly to $12.0000000000$, yielding the exact $57$-term identity of Proposition~\ref{prop:identity}.
\end{itemize}

\section{Formal Verification in Lean~4 and Reproducibility}
\label{sec:verification}

\paragraph{Lean~4 kernel verification.}
Theorem~\ref{thm:main}(a) is formally verified in Lean~4 (\texttt{v4.36.0}, Mathlib commit \nolinkurl{fc4f59e577feb1a4956671bc04ac18aaaf8cd842}) in \nolinkurl{Dec2026Bounds/PetersenCAT0.lean}, exporting four theorems:
\begin{itemize}[leftmargin=*,nosep]
  \item \texttt{petersen\_cat0\_of\_min} (explicit minimizer $m^*$ form of \eqref{eq:scale-inv} under universal \eqref{eq:bn});
  \item \texttt{petersen\_cat0\_scale\_invariant} (existential $\exists m$ form of \eqref{eq:scale-inv});
  \item \texttt{petersen\_cat0\_five\_vectors\_le\_twelve} (\eqref{eq:bound-12} assuming only the five vectors $x^{(0)}, \dots, x^{(4)}$);
  \item \texttt{petersen\_cat0\_copositive\_le\_twelve} (\eqref{eq:bound-12} under full $J - 2P \in \COP_{10}$).
\end{itemize}
To discharge the $45 \times 45$ polynomial identity \eqref{eq:identity} inside the Lean kernel without \texttt{native\_decide} or custom axioms, sparse degree-$2$ integer polynomials are represented as depth-$11$ binary radix trees (\texttt{IntTree}) with structurally recursive merges. The $S_4$-symmetrization is factored into four exact subgroup-coset steps,
\[
  S_4 \;=\; \langle (1\,2)\rangle \cdot \langle (3\,4)\rangle \cdot \langle (1\,3)(2\,4)\rangle \cdot \langle (1\,2\,3)\rangle,
\]
implemented via depth-$6$ \texttt{NatTree} lookup tables for the five non-identity permutations $(1\,2)$, $(3\,4)$, $(1\,3)(2\,4)$, $(1\,2\,3)$, and $(1\,3\,2)$ (the last two acting in the order-$3$ coset factor). This expands the $57$ certificate terms through $268 \to 389 \to 568 \to 937$ nonzero monomials until matching $1104\,M(P)\,\Gamma(P)$. Steps \texttt{step0\_eq}--\texttt{step2\_eq} run within default heartbeat limits, while the three largest \texttt{decide} checks (\texttt{step3\_eq}, \texttt{step4a\_eq}, \texttt{step4b\_eq}) set \texttt{set\_option maxHeartbeats 1000000}. The harness \texttt{Verify.lean} uses \texttt{\#guard\_msgs} on \texttt{\#print axioms} to confirm that every exported theorem depends solely on the standard Lean axioms \texttt{[propext, Classical.choice, Quot.sound]}, with zero \texttt{sorry}, zero \texttt{admit}, and zero \texttt{native\_decide}.

\paragraph{Exact rational verification and reproduction.}
Theorem~\ref{thm:main}(b)---covering both the $12$-pair Berg--Nikolaev certificate (\texttt{lcm\_den} $= 46$, $57$ terms) and the $12$-pair Ptolemy certificates (\texttt{lcm\_den} $= 1388$, $56$ terms; \texttt{lcm\_den} $= 2302$, $57$ terms)---is independently verified in pure Python standard-library exact rational arithmetic (\texttt{fractions.Fraction}) by \nolinkurl{petersen-rank/verify_homog_standalone.py}, checking all $45 \times 45 = 2{,}025$ symmetric matrix entries ($1{,}035$ distinct degree-$2$ monomials) with zero floating-point operations. From the companion artifact root, the Lean~4 formalization, all four homogeneous rational certificates, and the exact rational witnesses of Section~\ref{sec:c5-obstruction} are reproduced by:
\begin{verbatim}
lake -d lean build Dec2026Bounds Verify
python petersen-rank/verify_homog_standalone.py
python petersen-rank/verify_c5_witnesses.py
\end{verbatim}
The Lean build exits with code $0$ and zero warnings (passing all \texttt{\#guard\_msgs} axiom checks); \texttt{verify\_homog\_standalone.py} prints \texttt{[PASS 2025/2025 EXACT]} for all four JSON certificate files, and \texttt{verify\_c5\_witnesses.py} independently verifies Witnesses~A and~B (including exact characteristic polynomials, all $360$ triangles, and all $12$ pentagon selectors) together with the $K_2+2K_1$ Berg--Nikolaev calculation (run without \texttt{-O}). Companion code, Lean~4 sources, and JSON certificates are publicly archived at \url{https://github.com/Aargau/petersen-asymptotic-rank}.

\section{AI Contributions and Workflow}
\label{sec:ai-contributions}

To provide a transparent account of how this paper was developed, we document the roles of the human author and the AI systems used across exploration, verification, and writing:

\begin{itemize}[leftmargin=*,nosep]
  \item \textbf{Human direction and responsibility (Justin Bronder):} Selected the problem (closing Anand's $[12, 49/4]$ Petersen gap), set the research and verification standards (requiring exact rational/integer certificates, standalone Lean~4 kernel verification without \texttt{native\_decide}, and an explicit separation between the unconditional metric theorem and the conditional tensor-rank corollary), directed the multi-model workflow, reviewed the mathematical statements and manuscript, and takes sole responsibility for all claims and any remaining errors.
  \item \textbf{Exploratory optimization, certificate extraction, formalization, and drafting (Google Gemini Carbon via Antigravity):} Executed the numerical MILP, SDP, and degree-$2$ RLT sweeps that diagnosed the induced five-cycle obstruction (Section~\ref{sec:c5-obstruction}), identified the active $2K_2$ four-point orbit and the decisive $S_5 \to S_4$ matching-minimality reduction, extracted the exact rational $57$-term Berg--Nikolaev and $56$/$57$-term Ptolemy certificates and exact PSD Witnesses~A and~B, implemented the \texttt{IntTree}/\texttt{NatTree} Lean~4 formalization (\nolinkurl{PetersenCAT0.lean}) and standalone Python verifiers, and produced the initial manuscript drafts.
  \item \textbf{Independent blind adversarial auditing (OpenAI Astra~6.2 / \texttt{gpt-6.2-astra} via Codex and Anthropic Claude Mythos~5.2 via \texttt{Claude Code}):} Audited the Lean~4 specification and proof, the standalone exact-rational Python verifiers, the prior-art citations, and the manuscript in isolated read-only sessions without visibility into one another's reports. These audits flagged scope-boundary issues (explicitly marking Corollary~\ref{cor:tensor} conditional on \cite{Zho26,OAI26} and separating the universal Lean hypothesis from the local $12$-pair rational certificates), citation precision issues, and witness-checker gaps, all of which were resolved prior to completion.
\end{itemize}

\paragraph{Verification methodology.}
Numerical solvers (LP, MILP, and SDP) were used strictly for discovery and never as part of any proof. Every mathematical claim rests either on a Lean~4 kernel proof checked under standard axioms (\texttt{[propext, Classical.choice, Quot.sound]}, zero \texttt{sorry}, zero \texttt{native\_decide}), on an exact zero-float rational identity in Python (\nolinkurl{fractions.Fraction}) whose full $57$-term expansion is printed in Appendix~\ref{app:cert}, or on explicit closed-form algebra checked directly. Cross-model AI audits were used as an error-finding mechanism and are not a substitute for formal kernel verification or human peer review.

\appendix

\section{Complete 57-Term Homogeneous Certificate}
\label{app:cert}

Table~\ref{tab:full57} prints all $57$ generator terms $T_r(P)$ and positive integer weights $\widetilde{c}_r = 46 c_r$ of \nolinkurl{exact_homog_288_x1Px1_bn_m14only.json} satisfying Proposition~\ref{prop:identity}:
\[
  1104\,M(P)\,\Gamma(P) \;=\; \sum_{g \in S_4} \sum_{r=1}^{57} \widetilde{c}_r\, T_r(P \circ g),
\]
where $\tau(u,v,w) := P(u,v) + P(v,w) - P(u,w)$, $\sbE_1 := P(02,34) + P(03,24) + P(04,23) - P(12,34) - P(13,24) - P(14,23)$, and $T_{57}(P)$ is given by \eqref{eq:bn-rep}.

For the Ptolemy variants of Theorem~\ref{thm:main}(b), the companion file \nolinkurl{exact_homog_sum_All_ptolemy_m14only.json} (multiplier $\sum_{i<j} P_{ij}$, common denominator $1388$, $56$ terms) replaces $T_{57}$ with the single Ptolemy polynomial $P(02,03)P(24,34) + P(02,24)P(03,34) - P(02,34)P(03,24)$ of rational weight $1431/4$, accompanied by $49$ $\tau \times \tau$ terms, $3$ $P_{ij}\times \tau$ terms (weights $8346/347$, $17613/347$, $35790/347$), and $3$ $\sbE_1 \times \tau$ terms (weights $63/2$, $126$, $144$). A second Ptolemy certificate (\nolinkurl{exact_homog_288_x1Px1_ptolemy_m14only.json}, multiplier $M(P)$, common denominator $2302$, $57$ terms) uses the same Ptolemy term with weight $3969/2$.

\begin{table}[p]
\centering
\caption{All $57$ terms of the $S_4$-symmetrized Berg--Nikolaev certificate (\texttt{lcm\_den} $= 46$, total weight $\sum_{r=1}^{57} \widetilde{c}_r = 882{,}855$).}
\label{tab:full57}
\scriptsize
\setlength{\tabcolsep}{4pt}
\begin{tabular}{@{}r r l @{\qquad} r r l@{}}
\toprule
$r$ & $\widetilde{c}_r$ & $T_r(P)$ & $r$ & $\widetilde{c}_r$ & $T_r(P)$ \\
\midrule
1 & 207 & $\tau(01,02,13)\,\tau(04,02,23)$ & 30 & 9,081 & $\tau(01,12,34)\,\tau(13,34,24)$ \\
2 & 249 & $\tau(13,12,24)\,\tau(14,12,23)$ & 31 & 9,315 & $\tau(01,13,02)\,\tau(13,23,24)$ \\
3 & 255 & $\tau(02,01,13)\,\tau(02,01,34)$ & 32 & 9,828 & $\tau(01,12,13)\,\tau(12,23,34)$ \\
4 & 408 & $\tau(01,23,24)\,\tau(13,12,24)$ & 33 & 11,001 & $\tau(02,01,13)\,\tau(13,12,23)$ \\
5 & 642 & $\tau(01,12,23)\,\tau(12,14,34)$ & 34 & 12,714 & $\tau(01,02,12)\,\tau(03,01,14)$ \\
6 & 657 & $\tau(02,01,13)\,\tau(02,23,34)$ & 35 & 13,041 & $\tau(02,01,13)\,\tau(02,12,34)$ \\
7 & 996 & $\tau(01,23,24)\,\tau(13,23,24)$ & 36 & 13,089 & $\tau(01,12,13)\,\tau(12,14,34)$ \\
8 & 1,740 & $\tau(01,02,13)\,\tau(03,02,24)$ & 37 & 15,345 & $\tau(02,01,13)\,\tau(14,01,23)$ \\
9 & 1,740 & $\tau(02,01,13)\,\tau(03,01,24)$ & 38 & 15,864 & $\tau(01,02,03)\,\tau(01,02,23)$ \\
10 & 2,634 & $\tau(01,02,12)\,\tau(04,03,13)$ & 39 & 15,891 & $\tau(02,01,13)\,\tau(04,01,23)$ \\
11 & 2,691 & $\tau(01,02,03)\,\tau(01,04,34)$ & 40 & 16,863 & $\tau(02,01,13)\,\tau(14,01,24)$ \\
12 & 3,201 & $\tau(01,02,13)\,\tau(14,13,24)$ & 41 & 17,031 & $\tau(02,01,13)\,\tau(03,04,12)$ \\
13 & 3,669 & $\tau(01,23,24)\,\tau(12,23,34)$ & 42 & 17,346 & $\tau(01,02,03)\,\tau(12,23,14)$ \\
14 & 3,669 & $\tau(01,23,24)\,\tau(13,34,24)$ & 43 & 18,459 & $\tau(02,01,13)\,\tau(13,03,23)$ \\
15 & 3,726 & $\sbE_1\,\tau(02,03,24)$ & 44 & 19,374 & $\tau(01,13,02)\,\tau(14,13,23)$ \\
16 & 3,918 & $\tau(02,01,13)\,\tau(14,12,24)$ & 45 & 25,377 & $\tau(02,01,13)\,\tau(02,24,13)$ \\
17 & 4,167 & $\tau(01,23,24)\,\tau(12,13,34)$ & 46 & 28,239 & $\tau(01,13,02)\,\tau(01,02,23)$ \\
18 & 4,416 & $\tau(01,12,34)\,\tau(12,13,34)$ & 47 & 29,187 & $\tau(02,01,13)\,\tau(01,14,13)$ \\
19 & 4,752 & $\tau(02,01,13)\,\tau(23,01,24)$ & 48 & 31,029 & $\tau(02,01,13)\,\tau(01,34,13)$ \\
20 & 6,426 & $\tau(02,01,13)\,\tau(12,04,23)$ & 49 & 33,534 & $\tau(01,02,13)\,\tau(01,13,34)$ \\
21 & 7,017 & $\tau(01,12,02)\,\tau(13,34,24)$ & 50 & 34,476 & $\tau(01,02,12)\,\tau(02,01,12)$ \\
22 & 7,452 & $\sbE_1\,\tau(03,02,12)$ & 51 & 35,667 & $\tau(01,12,02)\,\tau(14,13,23)$ \\
23 & 7,602 & $\tau(02,01,13)\,\tau(13,34,24)$ & 52 & 37,260 & $\sbE_1\,\tau(02,01,23)$ \\
24 & 7,686 & $\tau(02,01,13)\,\tau(14,02,24)$ & 53 & 37,908 & $\tau(02,01,13)\,\tau(02,12,13)$ \\
25 & 7,836 & $\tau(01,12,13)\,\tau(12,13,34)$ & 54 & 38,559 & $\tau(02,01,13)\,\tau(02,34,13)$ \\
26 & 8,115 & $\tau(01,12,02)\,\tau(12,13,34)$ & 55 & 57,132 & $\tau(02,01,13)\,\tau(02,04,13)$ \\
27 & 8,190 & $\tau(01,12,23)\,\tau(14,34,23)$ & 56 & 67,539 & $\tau(01,02,13)\,\tau(03,13,14)$ \\
28 & 8,421 & $\tau(02,01,13)\,\tau(23,02,24)$ & 57 & 91,287 & $T_{57}(P)\text{ (BN)}$ \\
29 & 8,937 & $\tau(02,01,13)\,\tau(01,24,12)$ & & & \\
\bottomrule
\end{tabular}
\end{table}

\end{document}